# Secure Cloud Migration with RuralShield on AWS and Azure

**Mohammad Arman Ullah**
arman.ullah@outlook.com

## Abstract

Moving an application to the cloud can expose a private service or leave its interfaces connected to inconsistent copies of the same data. RuralShield stages a private deployment on AWS or Azure so that operators can review network protections and verify application behavior before switching traffic. We evaluated the data and application checks in this design. In a local appointment service, snapshot comparisons and workflows confined to one endpoint detected six of eight constructed faults. Following a booking across endpoints exposed a seventh fault, an isolated data store. A subsequent check that read every imported record through the service revealed the remaining error in a returned version number. All 53 workflow assertions passed in each of two private cloud deployments. In six transfers of 100,100 rows, verification accounted for more than a quarter of elapsed time in every run. These results illustrate why migration plans should include cross-interface tests and budget time for verification.

## 1. Introduction

Moving an application to the cloud changes its network boundaries and its connections to stored data. A team can inadvertently expose an internal service or connect one interface to an outdated database. Both problems can escape a routine health check. The challenge is to detect them while users can still rely on the original service.

RuralShield separates deployment from the decision to redirect users. An operator reviews the application, cloud destination and selected data in a desktop wizard. On an existing RuralShield installation in Amazon Web Services (AWS) or Microsoft Azure, the secure migration profile provisions a private network, an HTTPS entry point and a web application firewall. It then checks the deployed configuration against the approved plan.

Before a release administrator approves the switch, RuralShield can verify copied database tables, restore files for comparison and check expected responses from both services. The copies capture a fixed snapshot. Teams must keep the selected data stable through the switch or reconcile later writes separately.

Correctly copied records can still hide a broken workflow. Consider a clinic where two interfaces point to separate copies of the appointment table. Both display every imported visit. When a receptionist books a new visit through one interface, a colleague using the other cannot find it. Following a new booking across interfaces reveals the fault.

We compare which faults each check detects and measure how much time verification adds to a transfer. The AWS and Azure trials used the private configurations in Table 3. We tested fault detection and route changes locally. Figures 2 and 3 describe the broader security design. Its effectiveness against network threats remains untested in these trials.

# 2. Related work

## 2.1 Planning a move and verifying a copy

Migration research describes how teams select and adapt a target architecture [1, 2]. Microsoft's Java migration workflow illustrates the packaging step for an existing Tomcat application [3]. Our study begins with a candidate deployment, the copy under review before traffic moves. We ask what observations would give an operator a reason to reject that copy.

Storage tools provide evidence about the contents of the copy. AWS Database Migration Service compares source and destination rows [4]. AWS DataSync offers checksum verification for files [5]. A database comparison would find an extra row even if no client requested its identifier. An application can also misreport a value that storage preserved correctly. These two cases motivate observing the same data at both interfaces.

## 2.2 Testing behavior across requests

Wang et al. use relational invariants to reason about program equivalence after changes to a database schema [6]. Our tests inspect finite sequences of operations. A discrepancy supplies a counterexample to an expected behavior. Agreement covers only the inputs and transitions exercised.

Mutation testing evaluates tests by introducing deliberate changes [7]. Stateful API testing tools such as RESTler infer dependencies between requests and use execution feedback to generate sequences [8]. We specify a fixed sequence in which successive operations can use different endpoints. This choice isolates whether a test can expose a broken handoff even when each endpoint behaves correctly on its own.

# 3. Validation protocol

## 3.1 Review the candidate before changing the route

RuralShield stages the application in a separate directory. Its desktop wizard records the selected inputs and destination and requires confirmation before a live copy. A digest binds the review to the staged contents. Editing those contents requires a new review. An administrator prepares private networking and deploys the reviewed images.

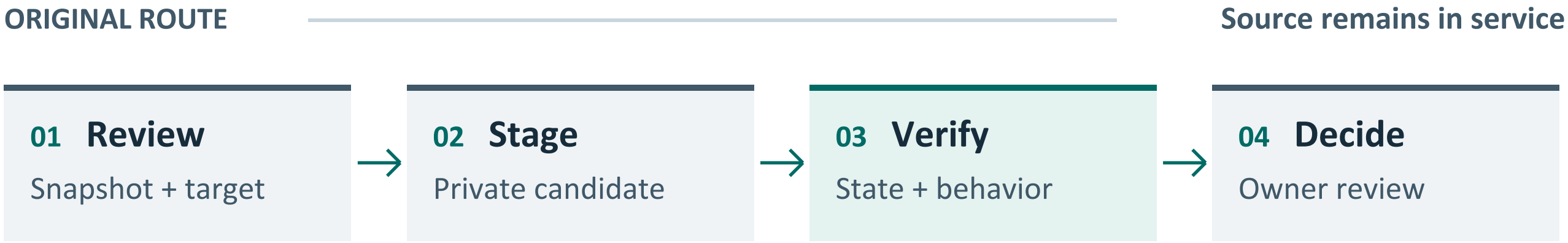

*Figure 1. The original route stays in service during staging and validation. The owner makes a separate decision about switching traffic.*

The separation lets a reviewer check an uncertain outcome before attempting another copy. If the client loses contact after an insert, a fresh session can establish whether the destination contains a complete schema. Repeating the operation without checking could obscure the first result.

## 3.2 Secure migration architecture on AWS

Figures 2 and 3 show the secure migration profile implemented in the deployment templates. Table 3 identifies the configurations used for the paired trials. On AWS, RuralShield checks the existing security services, publishes the reviewed image to Amazon ECR and uses CloudFormation to create the network and application stacks.

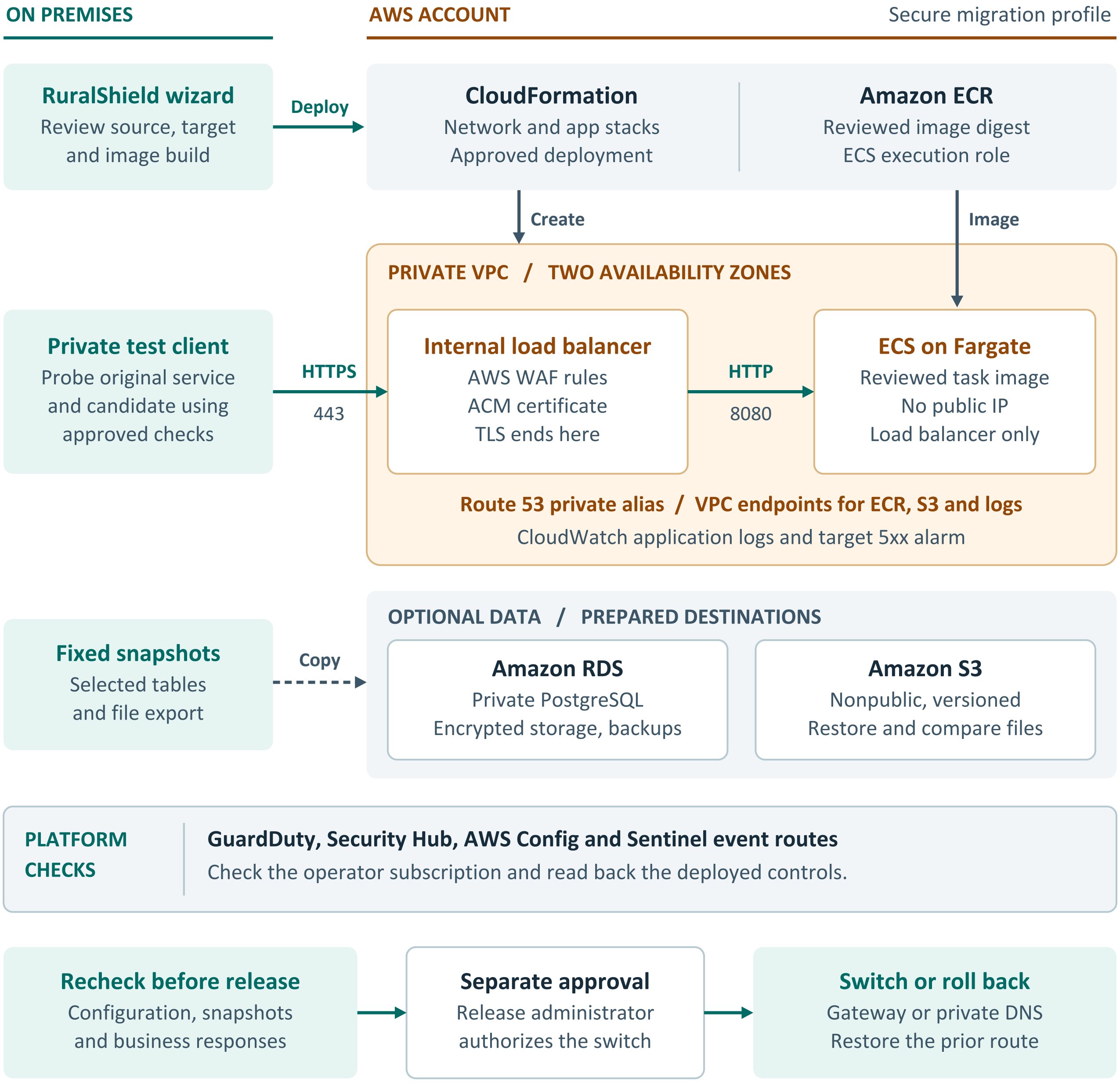

*Figure 2. AWS secure migration design. The internal load balancer terminates TLS and forwards HTTP on port 8080 to Fargate tasks. The task security group admits that traffic only from the load balancer. The dashed arrow shows optional snapshot transfers.*

The operator supplies private connectivity and DNS resolution for the test client. RuralShield checks the deployed settings before copying selected tables and files into prepared stores. The application owner configures runtime access to those stores separately.

### 3.3 Secure migration architecture on Azure

On Azure, RuralShield checks the existing security platform and deploys the candidate in a dedicated resource group using Bicep. Separate managed identities let Application Gateway retrieve its certificate from Key Vault and Container Apps pull the approved image from Azure Container Registry.

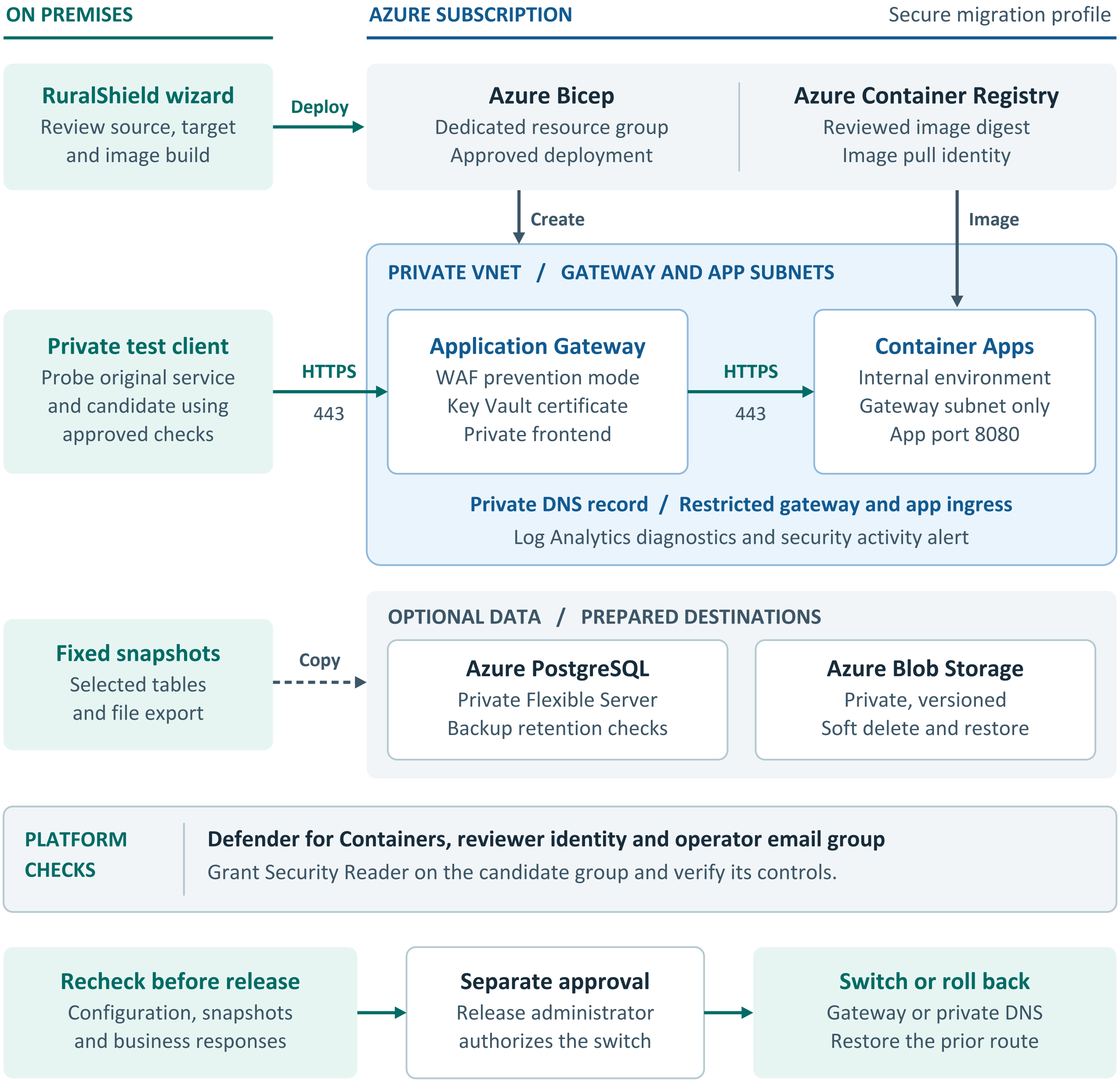

*Figure 3. Azure secure migration design. Application Gateway applies the web application firewall policy and uses a separate HTTPS connection to Container Apps ingress. The ingress accepts traffic from the gateway subnet and directs it to port 8080. The dashed arrow shows optional snapshot transfers.*

On both platforms, a configuration or snapshot mismatch blocks the switch. A release administrator can approve a route change after the private client verifies the expected responses. Rolling back restores the prior route. Any changes to the copied data require separate reconciliation.

### 3.4 Compare the imported state

The appointment fixture contains 12 synthetic SQLite records. Each record has an identifier, a UTC time slot, a state and a version. The importer inserts missing records conditionally, accepts identical records and rejects conflicts or unexpected rows. We ran the import twice and reconciled the destination against the source before and after exercising the service.

The snapshot check compares both the set of identifiers and the contents of each row. This matters because a client that knows only the expected identifiers cannot request an unexpected thirteenth record. The complementary readback check issues a request for each expected identifier through each endpoint and compares the returned body with the source row.

### 3.5 Exercise one endpoint at a time

The single-endpoint workflow tests the rules for changing an appointment. Updates require the current version. Deletion requires prior cancellation. Each sequence starts with a health request and a read of the first imported record, then uses a new identifier to exercise creation, rescheduling, cancellation and deletion. A final read checks that the imported record is unchanged.

Each of the 15 steps checks both the HTTP status and the response body. Malformed input, duplicate creation, a stale update and premature deletion must produce the specified rejection. A nominal success on any of those requests fails the test. Running the sequence separately at three endpoints yields 45 assertions.

### 3.6 Follow one booking across endpoints

The shared workflow passes one identifier between endpoints. Each operation relies on state left by its predecessor. Table 1 gives the expected history. An endpoint reading an isolated copy can pass the single-endpoint workflow and fail as soon as it tries to retrieve another endpoint's booking.

*Table 1. Expected history for one new booking. The final HTTP 404 confirms deletion.*

| Step | Endpoint | Operation | Expected result |
| --- | --- | --- | --- |
| 1 | Python | Create | 201, booked v1 |
| 2 | C# | Read | 200, booked v1 |
| 3 | C# | Reschedule | 200, booked v2 |
| 4 | Java | Read | 200, booked v2 |
| 5 | Java | Cancel | 200, cancelled v3 |
| 6 | Python | Read | 200, cancelled v3 |
| 7 | C# | Delete | 204, empty body |
| 8 | Java | Read | 404, absent |

The two workflows together yield 53 dependent assertions per cloud. Snapshot comparisons count records separately. We added exhaustive readback only during the local follow-up described in Section 4.

# 4. Which checks reveal a faulty migration?

## 4.1 Controlled local comparison

We ran the Python appointment handler on three loopback endpoints with in-memory stores. We introduced one fault at a time and reset the fixture before each check family. The health handler returns a fixed response without reading data. It serves as a control for reachability. The snapshot and workflow clients used the same comparisons as in the cloud trials.

We counted a detection when the observed status, response body or stored snapshot differed from the expected result. Each sequence stopped at its first discrepancy. The unchanged control passed every check. Three repetitions produced the same outcomes. The unit of analysis is a distinct fault, so the denominator remains eight.

*Table 2. Local fault detection. Yes marks a discrepancy. A dash means the check passed despite the fault. Readback was added after the initial comparison.*

| Constructed condition | Health | Snapshot | Single | Shared | Readback |
| --- | --- | --- | --- | --- | --- |
| First imported row missing | - | **Yes** | **Yes** | - | **Yes** |
| Last stored version changed | - | **Yes** | - | - | **Yes** |
| Unexpected row added | - | **Yes** | - | - | - |
| Duplicate creation accepted | - | - | **Yes** | - | - |
| Stale update accepted | - | - | **Yes** | - | - |
| Cancellation discarded | - | - | **Yes** | **Yes** | - |
| Third endpoint isolated | - | - | - | **Yes** | - |
| Last version misreported on read | - | - | - | - | **Yes** |
| **Faults detected out of eight** | **0** | **3** | **4** | **2** | **3** |

## 4.2 What each check adds

Snapshot comparison and the single-endpoint workflow together detected six faults. The shared workflow raised that count to seven. Only the shared workflow exposed the isolated third endpoint. Its store began with a correct copy, so direct reconciliation passed. A booking created elsewhere was absent when the third endpoint tried to read it.

The eighth fault changed the version returned for the last imported identifier while leaving storage intact. The single-endpoint workflow sampled the first identifier and the shared workflow created a fresh one. We therefore added readback of all 12 identifiers through all three endpoints. It exposed this fault, but the missed case informed the design. Its detection is exploratory.

Removing one column at a time from the expanded matrix shows which detections depend on that check. Without the single-endpoint workflow, six faults remain detectable. Removing snapshot comparison, the shared workflow or readback leaves seven in each case. Health adds no detections for these eight data faults. These counts describe the constructed cases and give no estimate of defect prevalence.

# 5. What transferred successfully on AWS and Azure?

## 5.1 Paired appointment deployments

On 16 December 2026, we built the Python, C# and Java samples with Podman and deployed the same image for each language to both providers. An administrator used CloudFormation on AWS and Azure Resource Manager on Azure. The Python service implements the appointment rules. C# and Java forward operations to a Python sidecar. The three endpoints share a table within each deployment.

*Table 3. Deployment settings. The appointment, relational and file exercises used separate stores.*

| Component | AWS | Microsoft Azure |
| --- | --- | --- |
| Application host | ECS Fargate, Ohio | Container Apps, East US 2 |
| Private access | Internal load balancer, HTTP | Internal ingress, HTTPS |
| Appointments | DynamoDB | Table Storage |
| PostgreSQL target | RDS 16.13, Ohio | Flexible Server 16.16, Central US |
| File destination | S3 | Blob Storage |

Both deployments passed 45 single-endpoint assertions and all eight steps of the shared booking. AWS retained the response status sequences. On Azure, all four client jobs completed successfully, and each client stops on the first mismatch. The Azure counts follow from those job outcomes and the client code. Both final snapshots matched all 12 source records.

DynamoDB checked the previous payload on each write. Azure Table Storage used an entity tag. The stale-update test submitted requests sequentially. The paired runs exercise forwarding and shared state with one implementation of the rules. The local fault study in Section 4 used Python at all three endpoints.

## 5.2 Relational and file checks

We copied a separate three-table fixture from SQL Server 2019 LocalDB, Oracle Database Free 23, PostgreSQL 16 and MySQL 8.4 to each managed PostgreSQL target. Its 17 rows included Unicode text, fixed-point amounts, nulls and a composite key. Generated label identifiers became ordinary values in the copy. The verifier hashes normalized rows, sorts the hashes and hashes their concatenation. This preserves duplicate counts while allowing retrieval order to vary.

All eight source-target pairs preserved the 17 rows. Independent queries checked join totals, inserts, updates, deletions and rejection of duplicate keys and orphan rows. Each pair refused an existing schema. Both destinations rejected an incorrect approval digest on the PostgreSQL path.

We also restored six files totaling 2,609 bytes and seven directories from each object store. Every path and file byte matched, including a Unicode path, an empty file and empty directories. The manifest covers content and paths. Ownership, permissions and timestamps require separate checks.

# 6. How much time does verification require?

## 6.1 SQL Server to managed PostgreSQL

We varied the size of a fixed SQL Server snapshot to measure how much time an operator should reserve for a verified copy. Each snapshot contained 100 clinics and 1,000, 10,000 or 100,000 visits distributed evenly across clinics. Every seventh visit had a null note. We transferred batches of 1,000 rows over TLS to fresh schemas on an RDS db.t4g.micro instance and an Azure Flexible Server B1ms instance.

The timer began before schema inspection and source hashing. The apply phase rechecked the source, copied the rows and verified them inside the destination transaction. The verify phase opened a fresh session and compared the committed schema and row hashes with the source. The timer stopped before a separate query checked the join count, sum of amounts and number of nulls. All 18 timed transfers passed that query.

*Table 4. Elapsed seconds for three runs per row. Each phase and the total have separate medians. The range covers observed totals. Provisioning is excluded.*

| Target and rows | Plan | Apply | Verify | Total | Total range |
| --- | ---: | ---: | ---: | ---: | ---: |
| AWS 1,100 | 2.06 | 4.83 | 4.31 | 11.21 | 7.43–14.39 |
| AWS 10,100 | 1.71 | 6.51 | 4.03 | 12.27 | 11.43–13.92 |
| AWS 100,100 | 4.34 | 37.57 | 16.26 | 58.57 | 56.91–59.72 |
| Azure 1,100 | 2.05 | 5.27 | 3.90 | 11.11 | 10.35–11.88 |
| Azure 10,100 | 1.85 | 8.89 | 5.67 | 16.81 | 15.61–17.05 |
| Azure 100,100 | 4.96 | 40.20 | 20.12 | 67.18 | 62.63–69.00 |

At 100,100 rows, the final check of committed data took a median of 16.26 s on AWS and 20.12 s on Azure. Dividing verification time by total time within each run gave median shares of 28.5% and 29.7%, respectively. These shares cover the final check alone. The apply phase also includes validation.

## 6.2 File restoration

A separate 64 MiB export contained a CSV of 100,000 synthetic visits and 31 deterministic binary files. Each round trip issued 33 writes including the manifest, four list operations and 131 reads. All 32 restored files matched the originals byte for byte. The repeated reads make elapsed time a measure of the entire procedure.

*Table 5. Seconds for one 64 MiB round trip per destination, including verification.*

| Operation | Amazon S3 | Azure Blob Storage |
| --- | ---: | ---: |
| Inventory | 12.84 | 13.44 |
| Upload and verification | 259.53 | 82.39 |
| Restore and verification | 164.03 | 42.74 |
| Total | 436.39 | 138.58 |

# 7. What did clients observe during a switch?

## 7.1 Planned route changes

We ran two independently developed applications on loopback. For httpbin 0.10.2 [9], we read a slide title from the JSON endpoint. For Datasette 0.65.2 [10], we built SQLite databases from the original CSV and each cloud restore, checked the 100,000-row counts and requested the value for visit 100,000. The labels S3 and Blob identify the origin of the files. The services and gateway ran locally.

Each adapter returned the selected value as plain text. A single client aimed to start one read every 50 ms and waited for each response before sending the next request. We counted transport errors, unexpected statuses and wrong values as misses. Each of three service pairs underwent five planned switches alternating with five recovery drills.

*Table 6. Planned switches. Times are medians of five calls in milliseconds. Probes span the original route, the candidate and the return.*

| Read path | Probes | Misses | Switch (ms) | Return (ms) |
| --- | ---: | ---: | ---: | ---: |
| httpbin | 173 | 0 | 619 | 123 |
| Datasette (S3) | 161 | 0 | 652 | 138 |
| Datasette (Blob) | 169 | 0 | 651 | 112 |

All 503 sampled reads succeeded. The switch call included preflight checks and verification of the new route. Median intervals between probe starts ranged from 71 to 79 ms across pairs. The longest gap was 178 ms. An interruption between probes could therefore go undetected.

## 7.2 Recovery after a controlled interruption

After switching, we made the candidate adapter return HTTP 503, waited one second and invoked the monitor once. The monitor restored the original route in all 15 completed drills. We measured recovery from injection to completion of the first successful read following a failed probe.

*Table 7. Five completed drills per pair. Recovery includes the one-second wait and probe delay.*

| Read path | Failed / sent | Median (s) | Range (s) |
| --- | ---: | ---: | ---: |
| httpbin | 86 / 260 | 1.151 | 1.114–1.167 |
| Datasette (S3) | 76 / 228 | 1.159 | 1.138–1.190 |
| Datasette (Blob) | 64 / 205 | 1.159 | 1.112–1.367 |

Probe spacing reached 1.19 s during the drills. The standard monitor checks every 15 s, so a failure just after a check could persist longer. These rehearsals establish the behavior of a local read path with controlled polling. DNS propagation and recovery of writes accepted by a failed candidate fall outside that measurement.

# 8. Discussion

## 8.1 Choosing checks for a migration review

Two defects in Table 2 lead to different decisions about test coverage. An unexpected row is invisible to a client restricted to known identifiers. A value altered only on read leaves storage unchanged. An operator who needs assurance about both properties must enumerate stored rows and check what the application returns for the expected identifiers.

The isolated endpoint illustrates a third requirement. A larger sample of existing records would still agree across initially identical stores. The discriminating event is a new write followed by a read through another endpoint. Choosing the order of operations matters as much as choosing the number of records.

## 8.2 Database cost boundary

We estimated the cost of the temporary databases from the time between creation and deletion requests, including setup, idle periods and interrupted attempts. AWS timing began with CloudFormation stack creation. Azure timing used client timestamps after the requests were accepted. These intervals approximate resource allocation and can differ from metered runtime.

*Table 8. Estimated compute and provisioned storage for the timing study at regional list rates [11–14]. Storage rates are monthly.*

| Target | Minutes | USD/h | GB | USD/GB-mo | Est. USD |
| --- | ---: | ---: | ---: | ---: | ---: |
| AWS Ohio | 22.55 | 0.016 | 20 | 0.115 | 0.0072 |
| Azure Central US | 25.21 | 0.01921 | 32 | 0.130 | 0.0105 |

We divided the monthly charge for provisioned storage by 730, added the hourly compute rate and multiplied the sum by allocation hours. The AWS interval exceeded its ten-minute minimum. The combined estimate of USD 0.0177 excludes object storage, network traffic, requests, IP addresses, workstation time and the earlier application deployment. We could not isolate invoice charges for these runs.

## 8.3 Limits of inference

The local faults were chosen to expose specific assumptions about the appointment service. All three endpoints use the same Python implementation of the business rules. Repeating the same cases checks reproducibility. A new application and independently chosen faults would be needed to estimate how often these checks find defects elsewhere.

We timed one provider at a time, AWS first. Each size occupied each position once per provider, and file operations overlapped the runs. Regions, instance types, order and workstation load differed. The measurements support planning for these fixtures. They cannot establish a provider ranking or predict behavior during concurrent writes.

# 9. Conclusion

A migration review should follow a newly created record across the interfaces that must share it. In our controlled study, this was the only check that revealed an isolated endpoint. Direct comparison found an unexpected row that client requests missed. Reading the imported records through the service exposed a version error that left the stored copy intact.

The time required to verify a copy also deserves its own measurement. At the largest tested size, checking committed data took more than a quarter of the elapsed time in each of the six transfers. The gateway rehearsals showed how to measure interruption independently, subject to the spacing of client probes.

The next test is to freeze the expanded suite before a second team selects faults in an independently implemented service. Repeating the handoff during concurrent writes would test whether users can still see the latest accepted change when the route moves.

# Reproducibility and trial accounting

The paired deployment used local RuralShield revision 0d18cd8. The timing and switching studies used revision 6d040a3. All records were synthetic. The author retained the diagnostic, fixture generators, individual timings, probe traces and pricing inputs locally. The cloud archives contain operational identifiers and remain private.

The author used ChatGPT and Codex to assist with implementation, analysis and manuscript preparation.

An earlier concurrent transfer series used a different schedule from Table 4. The 1,100-row and 10,100-row transfers took 31.17 and 82.70 s on AWS and 57.56 and 103.05 s on Azure. Both 100,100-row connections ended during insertion. A fresh query found neither destination schema, so those attempts have no completion times. In the smaller Oracle-to-Azure trial, a fresh query found a complete schema after the client stopped. A repeat of that path counts once in the eight source-target pairs.

One additional Datasette attempt ended before injection when Windows denied replacement of the route file. Table 7 includes the completed retry. Its unit is a completed interruption drill. The original attempt remains relevant to the reliability of the switching procedure.